\documentclass[10pt, conference]{IEEEtran}
\IEEEoverridecommandlockouts
\usepackage{cite}
\usepackage{amsmath,amssymb,amsfonts}
\usepackage{graphicx}
\usepackage{textcomp}
\usepackage{xcolor}
\usepackage{multirow}
\usepackage[normalem]{ulem}
\usepackage{lipsum} 
\usepackage{caption}
\usepackage{subfiles} 
\usepackage{algorithm2e}
\usepackage{array}
\usepackage[caption=false,font=small,labelfont=sf,textfont=sf]{subfig}
\usepackage{stfloats}
\usepackage{url}
\usepackage{verbatim}
\usepackage{cite}
\usepackage{hyperref}
\usepackage{amsmath}
\SetCommentSty{\small\ttfamily}

\SetKwComment{Comment}{//}{}

\RestyleAlgo{ruled}

\def\BibTeX{{\rm B\kern-.05em{\sc i\kern-.025em b}\kern-.08em
    T\kern-.1667em\lower.7ex\hbox{E}\kern-.125emX}}

\begin{document}

\title{In-Network PTP: Offloading IEEE-1588 to SmartNIC for Heterogeneous Cloud Environments
}

\author{\IEEEauthorblockN{{Sounak 'Shaun' Ghosh}$^{\dagger}$, {Pavani Kuppili}$^{\ast}$,  {Miriam Leeser}$^{\ddagger}$, {Michael Zink}$^{\dagger}$}
\IEEEauthorblockA{\textit{$^{\dagger}$University of Massachusetts Amherst, $^{\ast}$University of Utah, $^{\ddagger}$Northeastern University} \\
\{sounakghosh,mzink\}@umass.edu, \{pavani.kuppili\}@utah.edu, \{m.leeser\}@northeastern.edu}
}

\maketitle

\begin{abstract}
Precise time synchronization is critical for distributed cloud systems and data center applications, yet remains challenging in heterogeneous environments. Existing IEEE 1588 Precision Time Protocol (PTP) implementations rely on a hybrid architecture that combines hardware timestamping with software-based control loops, introducing non-deterministic delays between when timestamps are generated, offsets computed, and then clock is corrected. These delays can span thousands of clock cycles, causing the computed offset to become stale and limiting achievable synchronization accuracy. Furthermore, this latency is often exacerbated in heterogeneous cloud environments due to additional virtualization and orchestration layers. In this work, we present a SmartNIC architecture for in-network PTP processing, that moves the entire synchronization loop, including timestamping,  packet processing, offset computation, and PTP Hardware Clock (PHC) control, into the dataplane. Our design integrates a P4-programmable pipeline with custom RTL modules enabling low-latency and deterministic clock synchronization while remaining compatible with IEEE-1588 PTP. We implement our design on an FPGA-based platform and evaluate it on a heterogeneous cloud testbed; demonstrating up to \textbf{\(99{.}992\%\)} or \textbf{\(12{,}650\times\)} reduction in client-side PTP processing latency, and improved convergence time \& synchronization accuracy.
\end{abstract}

\vspace{-7.5pt}

\section{Introduction}
\label{sec:introduction}

Precise time synchronization is a fundamental requirement in distributed cloud and data center environments, enabling coordinated execution and time-sensitive applications. While the Network Time Protocol (NTP)~\cite{ntp} provides millisecond-level ($m s$) synchronization over wide-area networks, modern systems increasingly rely on the IEEE-1588 Precision Time Protocol (PTP)~\cite{ptp} to achieve sub-microsecond ($\mu s$) to nanosecond-level ($ns$) synchronization in local-area environments. However, maintaining precise time synchronization in modern cloud infrastructures becomes challenging as these environments have increasingly heterogeneous hardware and therefore have to rely heavily on virtualization and software orchestration layers. These additional layers introduce greater levels of abstraction between hardware and user-space, resulting in higher non-determinism in packet-processing and timing behavior. Furthermore, only a subset of nodes typically have access to high-quality reference clocks, and precise time must be distributed throughout the network, making synchronization accuracy highly sensitive to network variability, host processing delays, and system heterogeneity~\cite{zarick_transclk}.

\begin{figure}
    \includegraphics[width=\columnwidth]{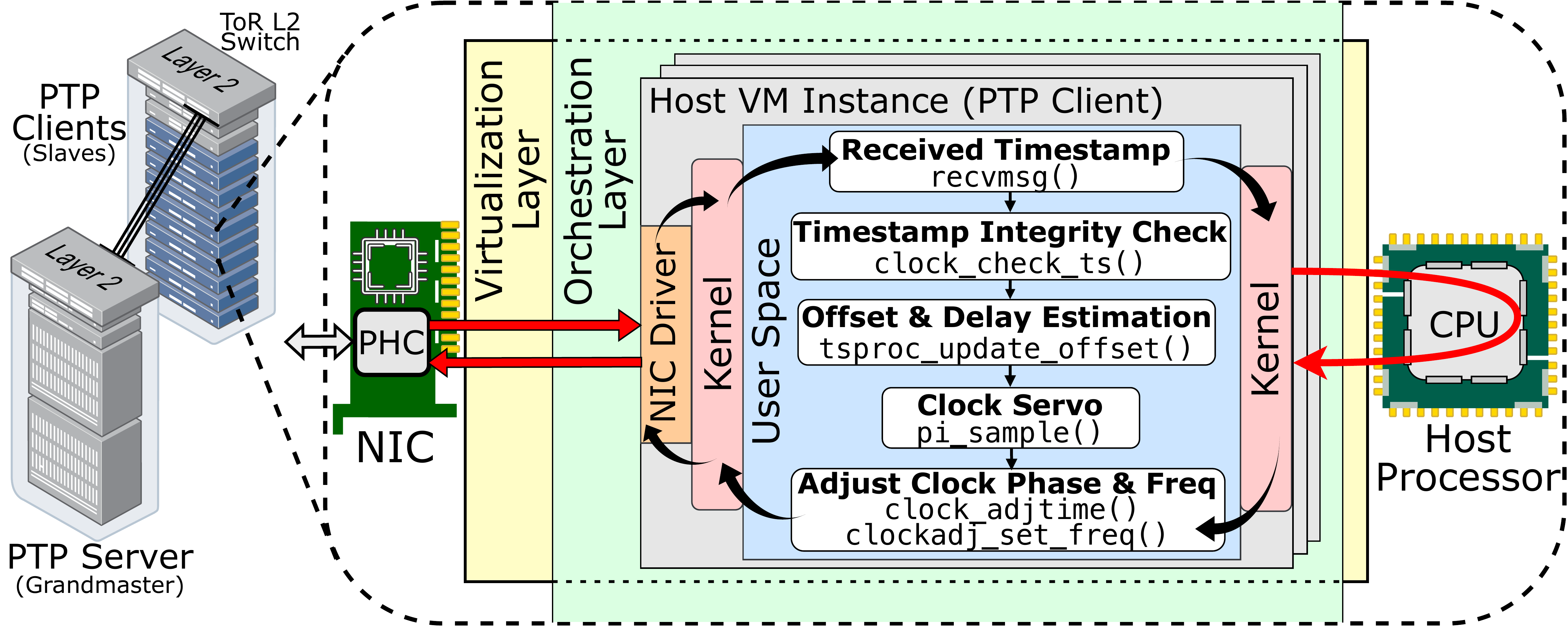}
    \caption{Conventional PTP on a VM node in cloud/data-center environments. NIC PHC depends on user-space processing.}
    \vspace{-5pt}
    \label{fig:nic_host}
\end{figure}

Conventional PTP synchronization architectures employ a hybrid design: timestamping is performed in the dataplane hardware, typically at the network interface card (NIC) by sampling the PTP Hardware Clock (PHC), while offset estimation and PHC correction are handled by software control loops running on the host~\cite{ptpd_correll}. Although hardware timestamping removes software-induced uncertainty, PHC synchronization still depends on host-based software processing. 
The PTP packet must traverse the network stack, the offset must be computed in user-space, and the correction command must then be sent back through the kernel and driver before the NIC PHC is corrected, as shown in Fig.~\ref{fig:nic_host}.
Consequently, even though the timestamp generation avoids software-induced uncertainty, the PHC control/actuation remains highly susceptible to it \cite{loschmidt_ethernet_ptp}. 

In standard PTP deployments, this results in a non-trivial and non-deterministic delay between the arrival of the \textit{Delay\_Resp} packet in an IEEE-1588 PTP exchange at the client NIC, the subsequent computation of clock offset and the application of the resulting correction to the PHC. This gap can span thousands of clock cycles (\S\ref{sec:latency}) and varies with NIC buffer queues, NIC driver-firmware interactions, kernel latency, OS scheduling and CPU load. During this delay, the PHC continues to drift, so the correction computed from the offset may already be \textit{stale} by the time it is applied. For systems targeting $ns$-scale precision, this delayed PHC correction significantly degrades tail synchronization accuracy (\S\ref{sec:stale_effect}). This problem is further exacerbated in heterogeneous cloud environments, where virtualization and orchestration layers add more timing uncertainty between the NIC hardware and the VM user-space PTP execution (Fig.~\ref{fig:nic_host}).

Recent works have explored hardware-assisted~\cite{hw_assist_ptp} and data-plane PTP processing ~\cite{dptp_kannan, p4ptp_pal, p4_ecpri_novojan}, yet these approaches stop short of implementing a complete clock synchronization loop in the dataplane. Consequently, they continue to depend on software-based offset computation or avoid data-plane clock correction altogether, retaining the same latency and variability bottlenecks. Other efforts, like DTP~\cite{dtp_lee} achieve high precision, but do not adhere to the IEEE-1588 protocol and require non-standard PHY-layer modifications spanning the entire datacenter network. Thus, existing approaches are unable to provide consistently high-precision synchronization in cloud settings, prompting a need for architectures that eliminate control-plane dependency from the critical clock synchronization loop.

We propose a P4~\cite{p4} based SmartNIC architecture for PTP clients that moves the entire clock synchronization loop, including packet timestamping \& processing, offset computation, and clock correction, into the dataplane. Our design utilizes programmable P4 pipelines interfaced with custom RTL modules to implement sequence-aware timestamp assembly, statistical-filter based offset estimation, \& a PI-controlled PHC, enabling deterministic \& low-latency clock synchronization while remaining compatible with existing PTP control-plane daemons. By eliminating host-processing from the synchronization path, our design improves timing precision across heterogeneous cloud environments while enabling precise time access  for emerging in-network/data-plane applications like In-Network Telemetry (INT) \cite{p4_int_oct} etc.

We implement our proposed SmartNIC architecture on a Field-Programmable Gate Array (FPGA) platform and evaluate it across a heterogeneous cloud testbed, where only one node has access to a high-quality GPS clock, while others have to be synchronized via the network. Our results demonstrate improved synchronization accuracy and reduced jitter compared to conventional host-based PTP implementations. Accordingly, the main contributions of this paper are:
\begin{itemize}
\item We propose a SmartNIC architecture for in-network PTP synchronization in cloud/data-center environments integrating a P4-programmable pipeline \& custom RTL logic.
\item We design a novel hardware datapath for $ns$-scale PTP computation in the dataplane, including packet processing, timestamping, offset PDV noise filtering \& estimation, and PHC adjustment—all at line rate.
\item We implement the SmartNIC design on an FPGA and deploy it on a cloud testbed to demonstrate end-to-end PTP synchronization between two nodes.
\item We show that our In-Network PTP design reduces PHC correction latency up to a factor of \textbf{\(12{,}650\times\)} or \textbf{\(99{.}992\%\)}, leading to improvement in convergence rate and overall synchronization quality over host-based PTP. 
\end{itemize}

\section{Background \& Motivation} 
\label{sec:background}


\subsection{IEEE-1588 Precision Time Protocol}

The IEEE-1588 Precision Time Protocol (PTP) synchronizes time between networked nodes through periodic exchange of four messages between a PTP Master (server) and PTP Slave (client): \textit{Sync}, \textit{Follow\_Up}, \textit{Delay\_Req}, and \textit{Delay\_Resp}. These exchanges generate four timestamps $(t_1,t_2,t_3,t_4)$ corresponding to packet transmission \& reception events at the server and client. The server generates $t_1$ when transmitting the \textit{Sync} packet. Upon receiving the \textit{Sync} packet at the Ethernet MAC interface, the client NIC samples its PTP Hardware Clock (PHC) to generate $t_2$, and later extracts $t_1$ from the received \textit{Follow\_Up} packet. The client then transmits a \textit{Delay\_Req} packet and generates $t_3$ at the NIC egress. When the server receives the \textit{Delay\_Req}, it generates $t_4$, inserts it into the \textit{Delay\_Resp} payload, and returns it to the client. Therefore, the client  extracts $t_1$ \& $t_4$ from the packets received from the server, and generates $t_2$ \& $t_3$ by sampling its PHC. Once the \textit{Delay\_Resp} arrives, the client estimates the instantaneous phase offset relative to the server clock as:
\begin{align}
Phase\;O\text{ff}set \Rightarrow \phi[n] &= [(t_4 - t_3) - (t_2 - t_1)]/2
\label{eq:phase_offset}
\end{align}
However, correcting only the instantaneous phase offset is insufficient for $ns$-scale synchronization because the server and client PHCs are driven by independent oscillators that might have different residual frequency and may further deviate due to physical effects. As a result, even after a phase correction aligns the client PHC to the server at a particular synchronization instant, any frequency offset causes the client PHC to begin accumulating phase error again. Therefore, to maintain stable alignment, high-precision PTP systems employ feedback-control mechanisms that continuously discipline the client PHC frequency based on the evolution of successive phase-offset measurements. Given phase-offset samples $\phi[n]$ and $\phi[n-N]$ estimated at update times $t[n]$ and $t[n-N]$, the relative frequency error can be approximated as:
\begin{align}
Frequency\;O\text{ff}set \Rightarrow \Delta f &= \frac{\phi[n]-\phi[n-N]}{t[n]-t[n-N]}
\label{eq:freq_offset}
\end{align}

\subsection{Host-NIC PHC Correction Loop \& Stale Offset Effects}

In conventional PTP implementations, the client NIC possesses all four timestamps $(t_1,t_2,t_3,t_4)$, required for clock synchronization, immediately after the \textit{Delay\_Resp} message is received. However, PHC correction is not performed directly within the NIC dataplane. Instead, the packet and associated timestamps traverse the NIC RX Buffer, NIC driver, OS kernel, \& user-space PTP daemon, where offset estimation and PI-controller computations are performed before clock-correction commands are propagated back to the NIC PHC (Fig.~\ref{fig:nic_host}).

This host-mediated synchronization loop introduces a non-trivial delay between timestamp acquisition and PHC actuation. During this interval, the client PHC continues evolving using its previous frequency increment, causing the measured phase offset to become stale before correction is applied. Consequently, the computed correction no longer accurately reflects the instantaneous server-client clock relationship when the PHC is corrected. 
Furthermore, because host-side processing latency is impacted by NIC/kernel buffer queues, OS scheduling, interrupt handling, and driver interaction the delay is highly non-deterministic across PTP sequences. In cloud environments, these effects are exacerbated due to virtualization layers which require duplication of NIC buffers for virtualized drivers for each VM instance thereby increasing delay and software induced jitter.

\section{SmartNIC Design}
\label{sec:design}

\begin{figure*}
\centering
\begin{minipage}[b]{0.3\textwidth}
  \centering
  \includegraphics[width=\columnwidth]{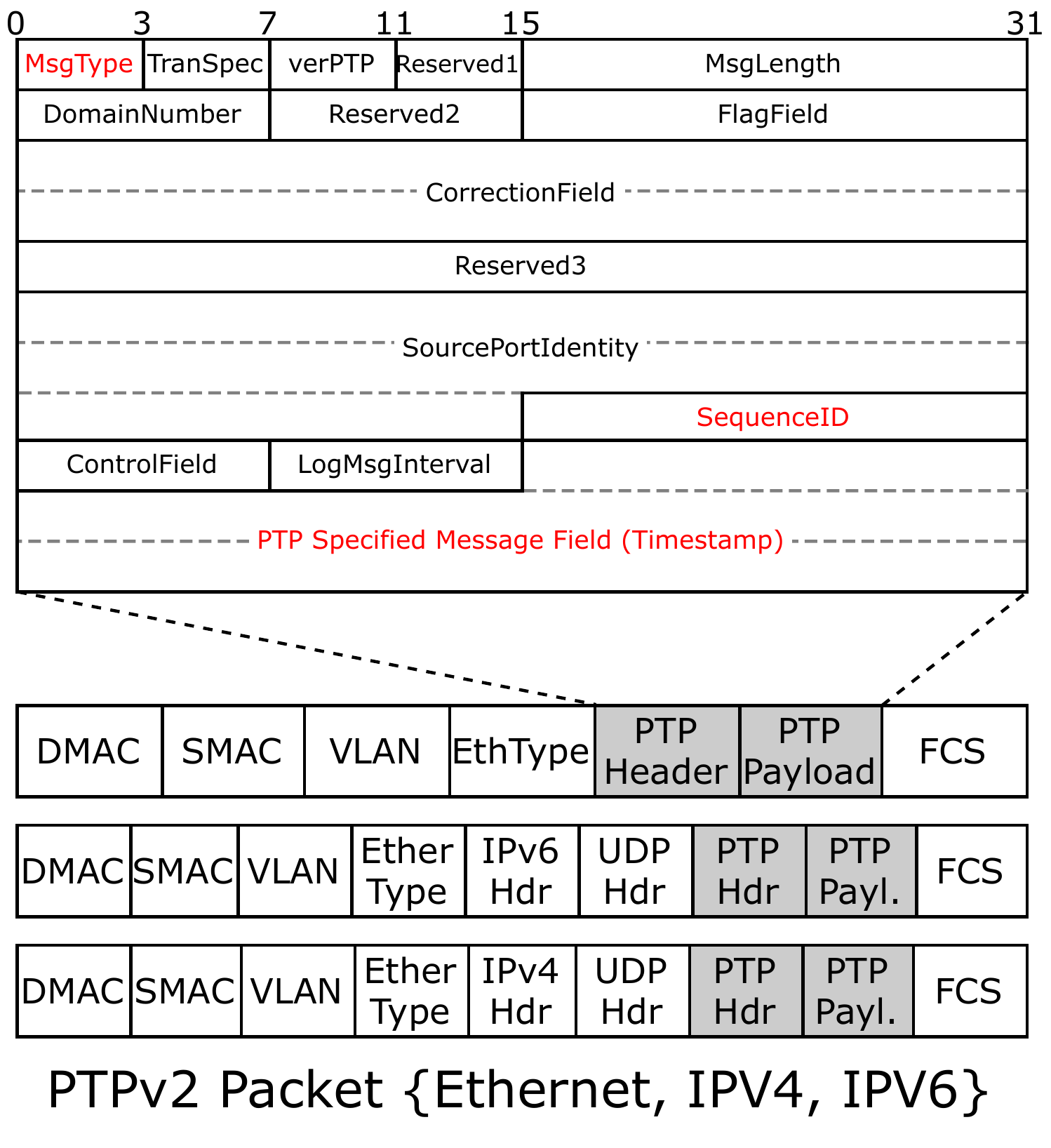}
  \captionof{figure}{Fields in red are used by P4.}
  \label{fig:ptp_pkts}
\end{minipage}%
\begin{minipage}[b]{0.7\textwidth}
  \centering
  \includegraphics[width=\columnwidth]{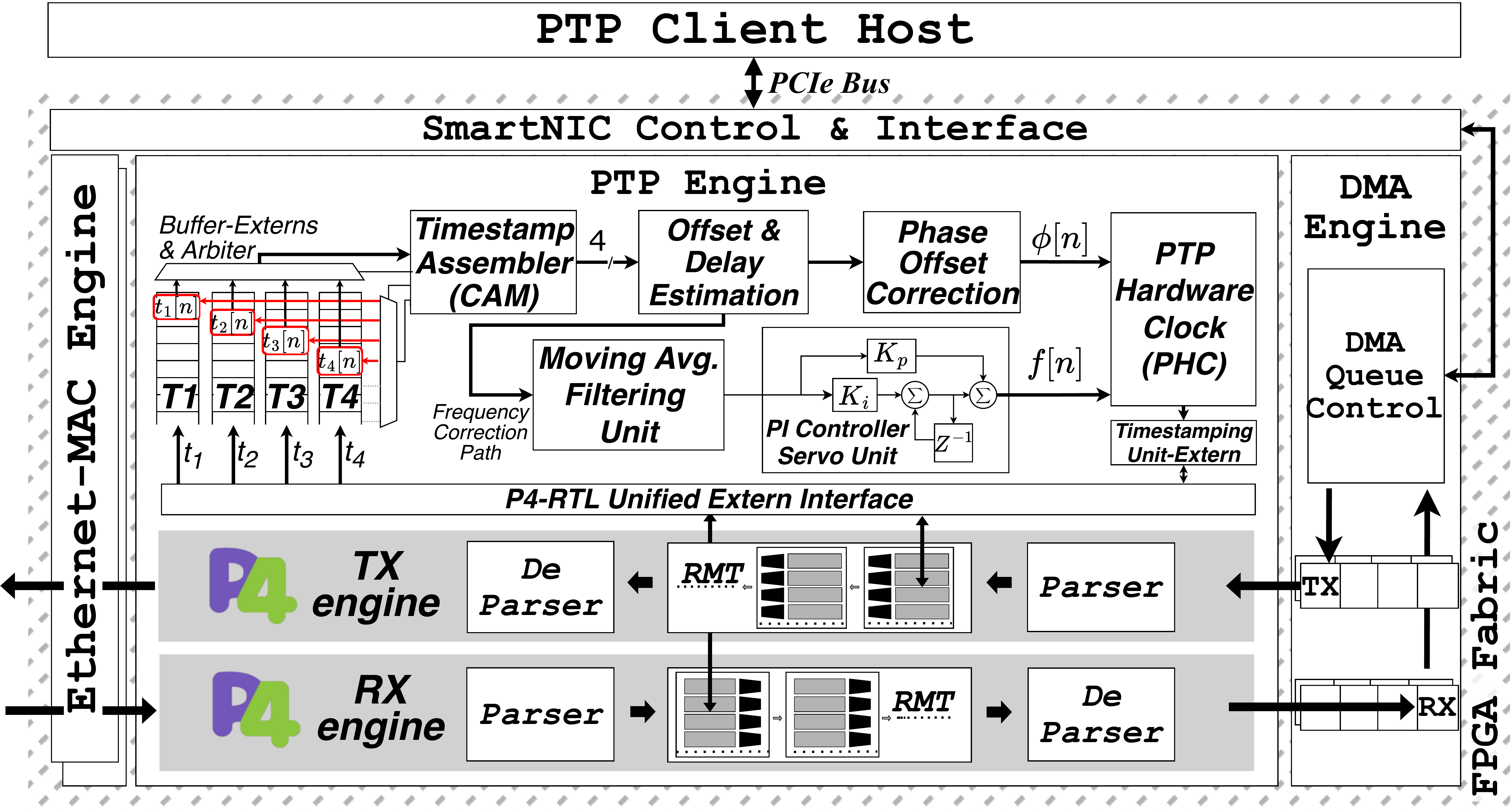}
  \captionof{figure}{P4-Programmable SmartNIC for IEEE-1588 PTP.}
  \label{fig:PTP_NIC_Arch}
\end{minipage}
\end{figure*}

\subsection{Architecture Description}

To eliminate host-software latency from the PHC correction loop and reduce the impact of client-side network congestion on PTP accuracy, we place the entire IEEE 1588 synchronization pipeline within the SmartNIC as an independent PTP Engine positioned between the MAC and DMA subsystems, as shown in Fig.~\ref{fig:PTP_NIC_Arch}. PTP packets are processed and timestamped immediately upon arrival from the MAC on the RX path and upon departure from the NIC packet buffer on the TX path. By positioning the PTP Engine before the RX buffer in the DMA subsystem, PTP processing is agnostic of host-bound RX queues and the queuing delays introduced by bursty or high volumes of incoming traffic.

The PTP Engine architecture consists of two coupled datapaths. First, the P4-programmable RX/TX engines (\S\ref{sec:p4}), positioned on the SmartNIC packet forwarding datapath, parse packets at line rate, identify PTP messages, extract protocol metadata, and invoke the hardware timestamping-unit (TSU) extern coupled to the PHC. Second, the PHC synchronization datapath performs timestamp assembly, offset estimation, filtering, servo control, and PHC correction in parallel with the packet-streaming path. This datapath consists of four hardware stages organized as a feedforward pipeline. An out-of-order timestamp assembler (\S\ref{sec:assembler}) correlates asynchronous timestamp events $(t_1$--$t_4)$ associated with each PTP exchange (\texttt{sequenceID}) into complete tuples regardless of RX/TX arrival order. A phase and frequency correction pipeline (\S\ref{sec:correction}) then estimates synchronization error, filters packet-delay variation (PDV) noise, and drives a proportional-integral (PI) controller based clock servo for PHC discipline. Finally, the PHC (\S\ref{sec:phc}) operates as an independent numerically controlled oscillator that provides $ns$-resolution timestamps to the TSU extern while accepting both coarse phase adjustments and continuous frequency corrections from the PI-controller servo pipeline.

This decomposition separates three functions commonly intertwined in PTP software stacks: protocol parsing \& timestamp acquisition, asynchronous timestamp correlation, and closed-loop clock control. Because the synchronization pipeline operates independently of packet forwarding, PHC correction proceeds without stalling the datapath and with bounded hardware latency independent of operating-system scheduling, interrupts, or userspace daemon execution. The use of P4 for the parsing front-end allows the protocol handling logic to be reconfigured for alternative PTP profiles, transport encapsulations, or synchronization metadata formats. 
The following subsections detail the design of each stage.

\subsection{P4 RX/TX Engines}
\label{sec:p4}

The P4 RX \& TX Engines parse Ethernet, VLAN, IPv4/IPv6, UDP, and IEEE-1588 headers directly within the SmartNIC datapath and extract synchronization metadata including PTP message type and sequence identifier (\texttt{sequenceID}) fields. The P4-RX Engine identifies incoming \textit{Sync}, \textit{Follow\_Up}, and \textit{Delay\_Resp} packets and invokes Timestamping-unit (TSU) Extern interfaced to the PTP Hardware Clock (PHC). The generated ingress timestamps, represented as \{48-bit sec, 32-bit nsec\} tuples, are paired with the corresponding PTP \texttt{sequenceID} and forwarded to the associated \textit{T1}, \textit{T2}, or \textit{T4} Buffer-Externs. Similarly, the P4-TX Engine identifies outgoing \textit{Delay\_Req} packets and invokes the TSU Extern immediately before transmission to generate the corresponding egress timestamp $t_3$ and forwards it to the \textit{T3} Buffer-Extern. The timestamps sent to the \textit{T1-T4} Buffer-Externs trigger the PHC synchronization datapath for timestamp assembly, offset estimation, and PHC discipline, while the original packet gets reassembled and continues through the forwarding datapath of the SmartNIC at line-rate.

\subsection{Out-of-Order Timestamp Assembler}
\label{sec:assembler}

PTP packets belonging to different synchronization exchanges may arrive asynchronously and out of order across the RX and TX datapaths of the client SmartNIC. To correctly reconstruct the $(\texttt{sequenceID}, t_1,t_2,t_3,t_4)$ tuple associated with each exchange, we design an out-of-order timestamp assembler consisting of timestamp Buffer-Externs, an arbitration unit, and a content-addressable memory (CAM) based assembly engine.

\subsubsection{\textbf{Buffer-Externs \& Arbiter}}

To decouple the line-rate P4 RX/TX pipelines from the downstream assembly logic, each P4 match-action stage is connected to dedicated Buffer-Externs designed as lightweight FIFOs that store $(\texttt{sequenceID}, t_n)$ tuples generated by the P4 Engines. The Buffer-Externs absorb asynchronous timestamp arrivals without propagating backpressure into the P4 front-end. 

A centralized arbitration unit continuously monitors buffer occupancy and applies a FIFO priority scheduling policy across the \textit{T1--T4} buffers to serialize timestamp delivery to the CAM logic. Timestamp tuples are forwarded only when the downstream CAM path is ready, preventing simultaneous multi-source writes and isolating the assembly pipeline from asynchronous timestamp arrivals.

\subsubsection{\textbf{CAM-Based Timestamp Assembly Unit}}

The Content-Addressable Memory (CAM) array dynamically correlates out-of-order $t_1$--$t_4$ timestamp arrivals belonging to the same IEEE-1588 synchronization exchange using the PTP \texttt{sequenceID} as the lookup key. Incoming timestamp tuples are compared in parallel against all CAM entries to determine whether a matching \texttt{sequenceID} already exists. If a match is detected, the corresponding timestamp field is updated within the matched CAM row; otherwise, a new row is allocated for the \texttt{sequenceID}. Each row maintains an arrival counter that tracks timestamp insertion progress, enabling the assembler to tolerate arbitrary RX/TX arrival ordering while incrementally constructing the complete synchronization tuple. Once all four timestamps associated with a \texttt{sequenceID} have been received, the CAM outputs the assembled $(t_1,t_2,t_3,t_4)$ tuple and clears the row for reuse. Entries that remain incomplete after a configurable timeout are evicted to prevent resource exhaustion under packet loss.

\subsection{PHC Phase \& Frequency Correction Pipeline}
\label{sec:correction}



The PHC phase \& frequency correction pipeline enables delay and offset estimation along with PHC control \& synchronization entirely in the SmartNIC dataplane.

\subsubsection{\textbf{Offset Estimation \& Filtering Units}}
\label{sec:offset}

The offset estimation and filtering stages perform IEEE-1588 phase-offset estimation using the assembled $(t_1,t_2,t_3,t_4)$ timestamp tuples based on \eqref{eq:phase_offset}. The estimator computes the two-way synchronization error between the client PHC and the PTP server clock and classifies the resulting offset into either a coarse phase adjustment or a fine-grained frequency-correction path. Offsets exceeding a configurable threshold trigger a direct PHC phase correction mechanism, while smaller offsets are forwarded to a statistical filtering stage that suppresses noise due to packet-delay variation (PDV). 

The Filtering Unit applies a window-based moving-average filter across recent offset samples to smooth short-term jitter and provide a more stable error signal for the downstream PI-controller, which estimates persistent clock drift from the long-term successive offset behavior. Window-based filtering techniques for removing PDV due to background traffic have been proven to be more effective than prediction-based methods like Least-Squares and Kalman Filtering \cite{freire_fpga_ptp}.

\subsubsection{\textbf{Proportional-Integral (PI) Controller Servo Unit}}
\label{sec:pi}
A naive hardware approach for estimating the frequency offset between the client PHC and the PTP server clock would be to explicitly compute the derivative of successive phase offsets as described in \eqref{eq:freq_offset}. This method, however, creates a  cascade of problems: explicit differentiation requires additional time sampling beyond the timestamping of packets to estimate phase, essentially timestamping an estimate computed from timestamps. Furthermore, timestamping the phase computations with the imperfect PHC itself introduces residual frequency errors, contaminating the estimate even more. Hence, to avoid these pitfalls our design employs a PI-controller to not only compute frequency drift implicitly but also continuously compensate for both residual phase and frequency errors.

The PI-controller clock-servo consumes the filtered phase offsets produced by the Offset Estimation and Filtering Units and generates a frequency-correction word expressed in parts-per-billion (ppb), which is used to discipline the PHC oscillator. Although the error samples received by the PI-controller are instantaneous phase offsets between the PHC and the PTP server clock, the integral component of the controller implicitly learns the frequency offset by accumulating the long-term oscillator drift. This allows it to generate the correction word required to adjust the PHC frequency, maintaining a stable clock alignment.

\subsubsection{\textbf{PTP Hardware Clock (PHC)}}
\label{sec:phc}

To enable deterministic timestamp generation directly at packet ingress \& egress events as well as the ability to correct the clock being sampled to generate these timestamps, the PTP Engine incorporates an independent PTP Hardware Clock (PHC) which operates as a free-running time-of-day counter. Architecturally, the PHC is designed as a numerically-controlled oscillator (NCO) whose per-cycle increment is continuously disciplined by the PI-controller. This architecture enables continuous fine-grained frequency discipline for $ns$-scale offsets while also supporting direct coarse phase adjustment for large phase offsets.

For a nominal SmartNIC oscillator frequency $F$, the PHC advances using a baseline increment of $1/F \; ns$, corresponding to one clock tick per oscillator cycle. Our design enables frequency discipline by dynamically modulating the size of this increment using the PI-controller generated correction word, thereby altering the effective PHC frequency relative to the PTP server clock. For large phase offsets, the estimated offset is directly added to or subtracted from the PHC state to rapidly restore clock alignment before transitioning back to continuous frequency discipline.

\section{Implementation}
\label{sec:implementation}
This section describes the FPGA implementation and its deployment on a cloud testbed node.

\subsubsection{Hardware Implementation}
We implement the SmartNIC architecture on the AMD Alveo U280 FPGA using the OpenNIC shell framework. OpenNIC shell provides a lightweight and modular FPGA NIC architecture consisting of CMAC and QDMA subsystems, enabling the insertion of custom dataplane logic directly within the packet forwarding path between these subsystems.

The FPGA-based SmartNIC was deployed on a node as its LAN interface in the Open Cloud Testbed (OCT)~\cite{oct} using the OCT-FPGA development flow~\cite{oct_fpga}. The P4-programmable RX/TX Engines were compiled with the AMD VitisNetP4 compiler, which synthesizes high-level P4 packet-processing programs into RTL logic, and implemented using a P4 development framework demonstrated on OCT~\cite{p4_framework}. 

The dataplane PTP synchronization logic was implemented with RTL modules written using Verilog HDL and implemented on the FPGA platform using the AMD-Xilinx FPGA Development Suite. These custom RTL modules were interfaced to the P4 pipelines through a P4-RTL unified extern interface (Fig.\ref{fig:PTP_NIC_Arch}), enabling timestamp and sequence metadata to be forwarded directly into the PTP synchronization datapath. This architecture preserves programmability for packet processing while implementing latency-sensitive synchronization functions such as timestamp assembly \& PHC discipline in  RTL. Furthermore, to observe the internal behavior of the dataplane PTP operations, we exposed dedicated read registers from the SmartNIC PTP Engine to the host.

\begin{figure} [ht]
\centering
    \centering
    \includegraphics[width=\linewidth]{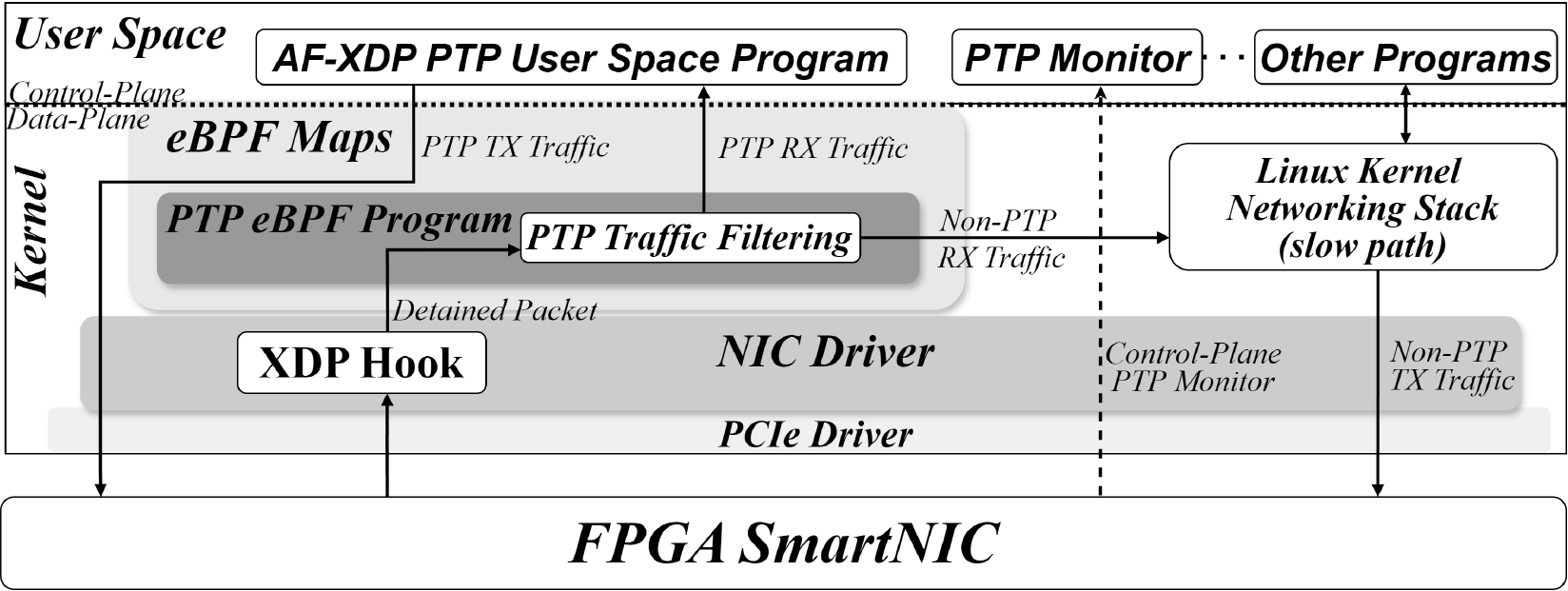}
    \caption{eBPF/XDP for minimal host software PTP processing.}
\label{fig:ebpf}
\end{figure}

\subsubsection{Software Implementation}

Because the SmartNIC PTP Engine performs packet processing, timestamping, offset estimation, PI-controller computation, and PHC correction directly in hardware, the host software stack is reduced to lightweight frame generation. The conventional \textit{linuxptp} userspace processing on the client was therefore replaced with a kernel dataplane transport path based on eBPF-XDP \& AF\_XDP as shown in Fig.~\ref{fig:ebpf}. The eBPF/XDP program was attached to the OpenNIC driver receive path which upon receiving the \textit{Follow\_Up} packet, generates and transmits the corresponding \textit{Delay\_Req} packet through the SmartNIC transmit datapath. Meanwhile, the server runs stock \textit{linuxptp}, keeping the exchange compliant to the IEEE-1588 standard. 

Control-plane orchestration, node provisioning, and experiment deployment on OCT were managed using CloudLab~\cite{cloudlab}.
\section{Evaluation \& Analysis}
\label{sec:evaluation}
This section first evaluates the impact of host-mediated PTP processing on synchronization accuracy and demonstrates the benefits of moving it into the dataplane. 

\begin{figure} [ht]
\centering
    \centering
    \includegraphics[width=\linewidth]{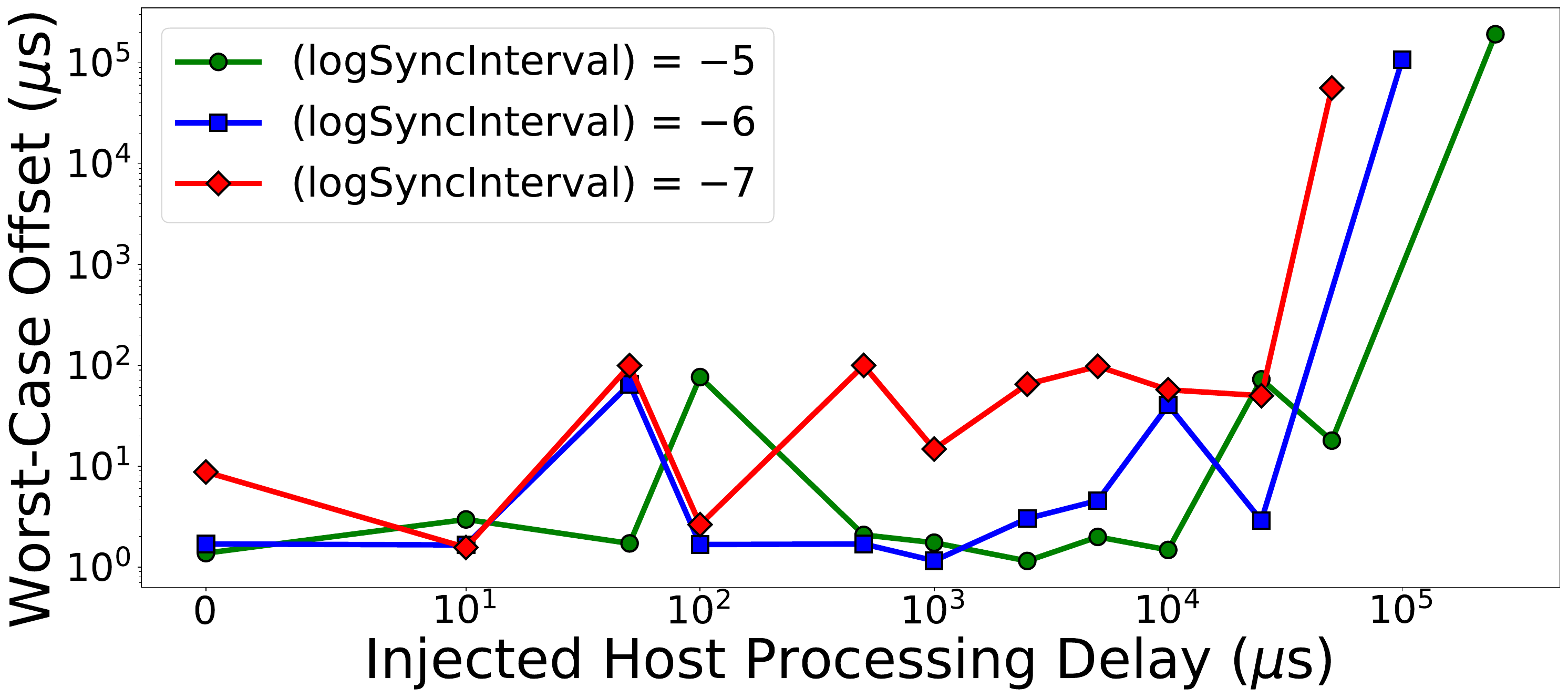}
    \caption{Increasing delay raises the worst-case offset, with severe synchronization quality degradation at large delays in conventional host-based PTP systems. }
\label{fig:host_delay}
\end{figure}

\subsection{Stale-Offset Effects from Host Processing Latency}
\label{sec:stale_effect}

To quantify how host-side processing delay affects PTP synchronization, we perform a controlled sensitivity experiment using the conventional host-based implementation. This experiment isolates the effect of packet-arrival-to-correction latency by injecting controlled delay into the host PHC correction path after the final PTP packet in a synchronization exchange is received, but before the computed correction is applied to the client PHC, allowing us to observe how delayed clock correction affects convergence, offset stability, and synchronization accuracy. 

Fig.~\ref{fig:host_delay} shows that increasing host-side correction delay directly degrades synchronization accuracy.  As the injected delay grows, the correction applied to the PHC increasingly reflects stale clock-state information, causing higher average absolute offsets and significantly higher worst-case offsets. At small PTP synchronization intervals i.e., higher PTP exchanges per second like 128/sec (\texttt{logSyncInterval}=-7), the effect becomes more pronounced, showing larger tails \& higher variability, as more packets are transmitted causing the NIC buffers \& kernel network stack to have longer queues, delaying the reception of packets and  correction of the clock.

\begin{figure}
    \centering
    \includegraphics[width=\columnwidth]{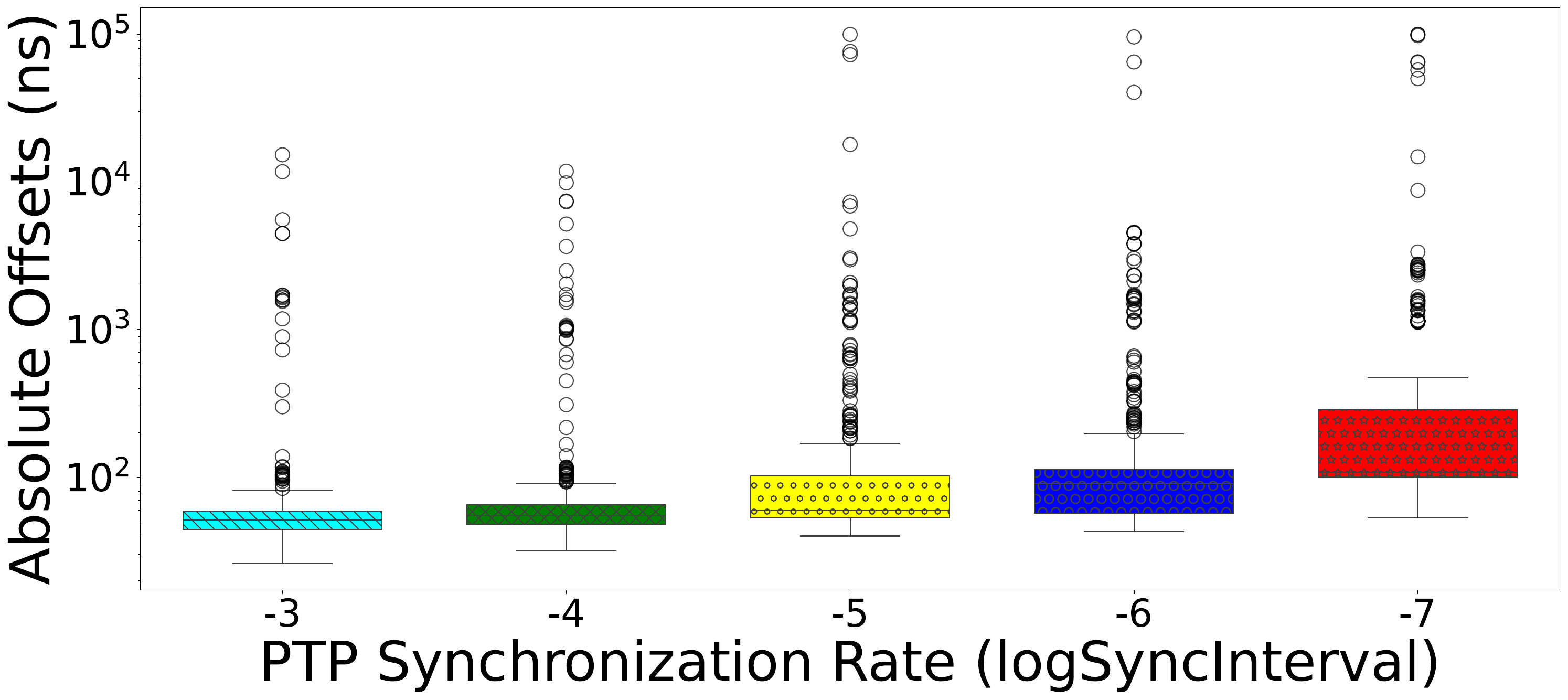}
    \captionof{figure}{For the conventional host-based PTP system, higher synchronization rates produce heavier offset tails and greater variability across the aggregate of all  injected ptp processing-delay configurations for each \texttt{logSyncInterval}.}
    \label{fig:high_sync_rate}
\end{figure}

These results confirm that the delay between timestamping and PHC correction is vulnerable to software induced uncertainty and NIC/kernel buffer congestion; it directly affects the stability and accuracy of the clock synchronization. This motivates moving the PTP processing into the SmartNIC dataplane before any packet buffering for RX occurs, where the correction can be applied with deterministic latency immediately after the timestamp five-tuple is assembled.

\subsection{PTP-Client Host Processing Latency Measurement}
\label{sec:latency}

We next measure the number of cycles required by the PHC correction loop in conventional host-based PTP and compare it against the SmartNIC implementation. We define packet-arrival-to-correction latency as the number of cycles between reception of the final PTP message required for offset estimation and the moment when the corresponding PHC correction is applied. In the standard PTP, this interval includes driver timestamp handling, kernel network stack queues and processing, userspace \textit{ptp4l} offset estimation \& PI-controller execution, \texttt{clock\_adjtime()} system call, and the driver callback that writes the correction to the NIC. In the FPGA-SmartNIC, the same interval is measured inside the FPGA dataplane from \textit{Delay\_Resp} reception to PHC correction.

For the host-based baseline, we instrument the NIC driver using eBPF kprobes. One probe is attached at the driver function that reads the receive hardware timestamp from the descriptor path, while a second probe is attached at the driver PHC-adjustment callback. Each probe records the host CPU cycle-counter value, and the difference between the paired probes is sampled a number of times. For the SmartNIC design, FPGA datapath counters exposed through read registers measure the FPGA cycles between arrival of the \textit{Delay\_Resp} timestamp event and the correction of the PHC.

\begin{figure}
    \centering
    \includegraphics[width=\columnwidth]{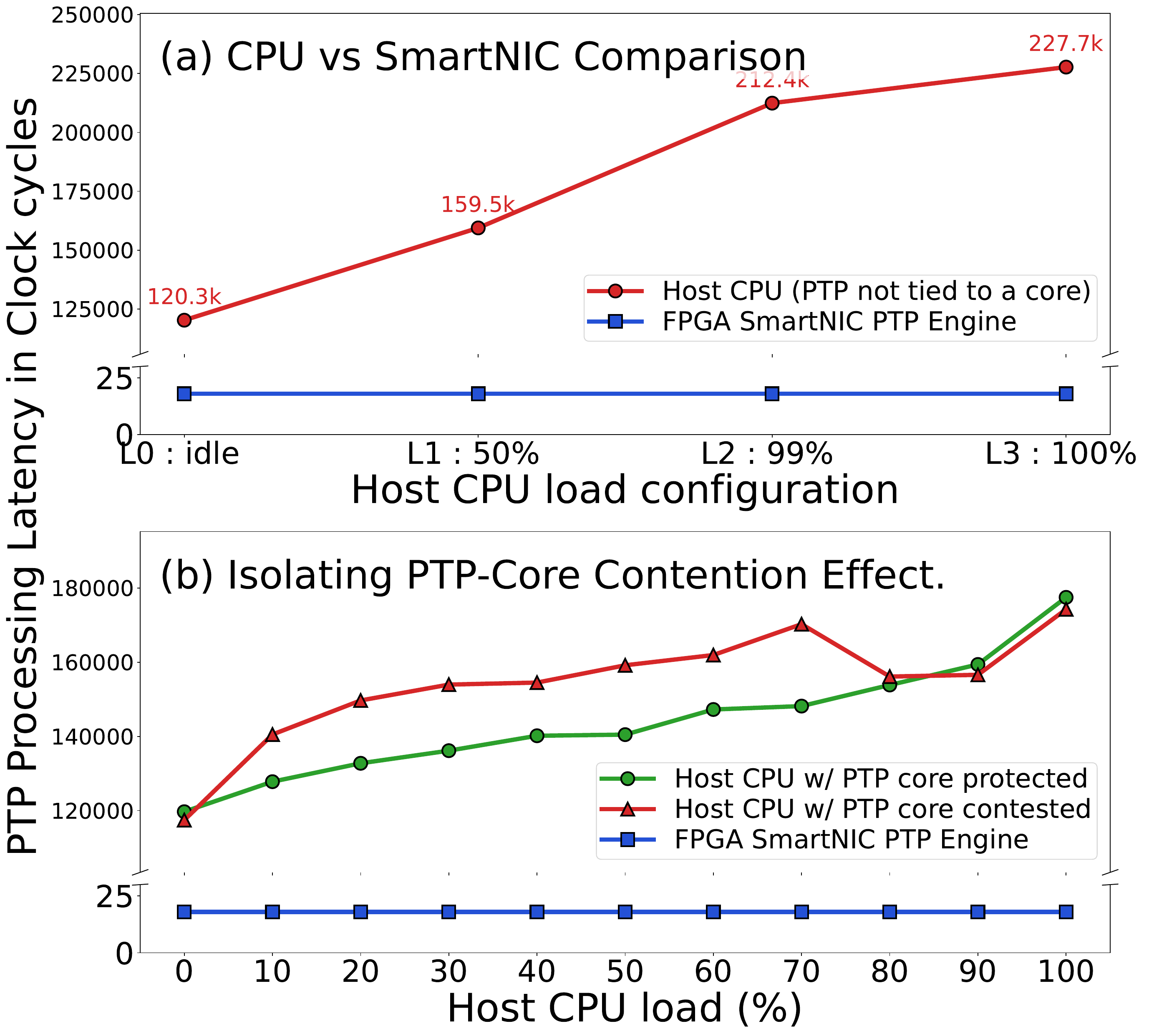}
    \captionof{figure}{Latency from \textit{Delay\_Resp} reception to PHC correction for the host CPU and SmartNIC, measured in compute cycles.}
    \label{fig:cpu_fpga_cyles}
\end{figure}

We repeat this measurement for two comparisons. First, we compare the host vs. FPGA SmartNIC PTP processing under four discrete CPU-load configurations, each run for 5 minutes to get the average of 300 samples. Second, to isolate PTP-core contention, we restrict PTP processing to one core and sweep CPU load from idle to 100\% in 10\% increments; running for 2 minutes each to get the average of 120 samples/point. In the PTP-core protected sweep, load is applied to all cores except the one running the PTP process; in the contested sweep, load is applied across all 64 cores. Fig.~\ref{fig:cpu_fpga_cyles} shows that the conventional host-based correction path requires \textbf{\(120k-225k\)}  cycles and exhibits significant increase as CPU load rises.

In contrast, the SmartNIC dataplane applies the correction through a fixed hardware pipeline, resulting in significantly lower $18$-cycle fixed latency, completely unaffected by host CPU load. These results directly support the motivation for moving PTP synchronization processing into the dataplane.

\subsection{Synchronization Accuracy}

We evaluate end-to-end synchronization accuracy using two experimental setups. In \textbf{Setup A}, a conventional Mellanox NIC with hardware timestamping and host-based \textit{linuxptp} is compared against the FPGA SmartNIC. The Mellanox baseline uses \texttt{logSyncInterval}=0, while the FPGA SmartNIC uses \texttt{logSyncInterval}=-6, following our prior observation that lower exchange rates yield lower offset variability for conventional PTP on our testbed (Fig.~\ref{fig:high_sync_rate}) and to provide a rate-changed comparison baseline between the conventional and In-Network PTP. In \textbf{Setup B}, an Intel X710 NIC and the FPGA SmartNIC are both configured at \texttt{logSyncInterval}=-7, providing a rate-matched comparison.

For both setups, the compared systems use the same server-client node configuration, network path, and network-layer configuration, providing a controlled comparison in which the principal differences are the client NIC and synchronization datapath. All systems are evaluated under high CPU load to introduce potential variability in host-side processing. For experimental setup A \& B, we record approximately 1000 \& 6000 PTP exchanges respectively after they reach steady-state synchronization and analyze the resulting distributions of synchronization offsets.

\begin{figure}
    \centering
    \includegraphics[width=\columnwidth]{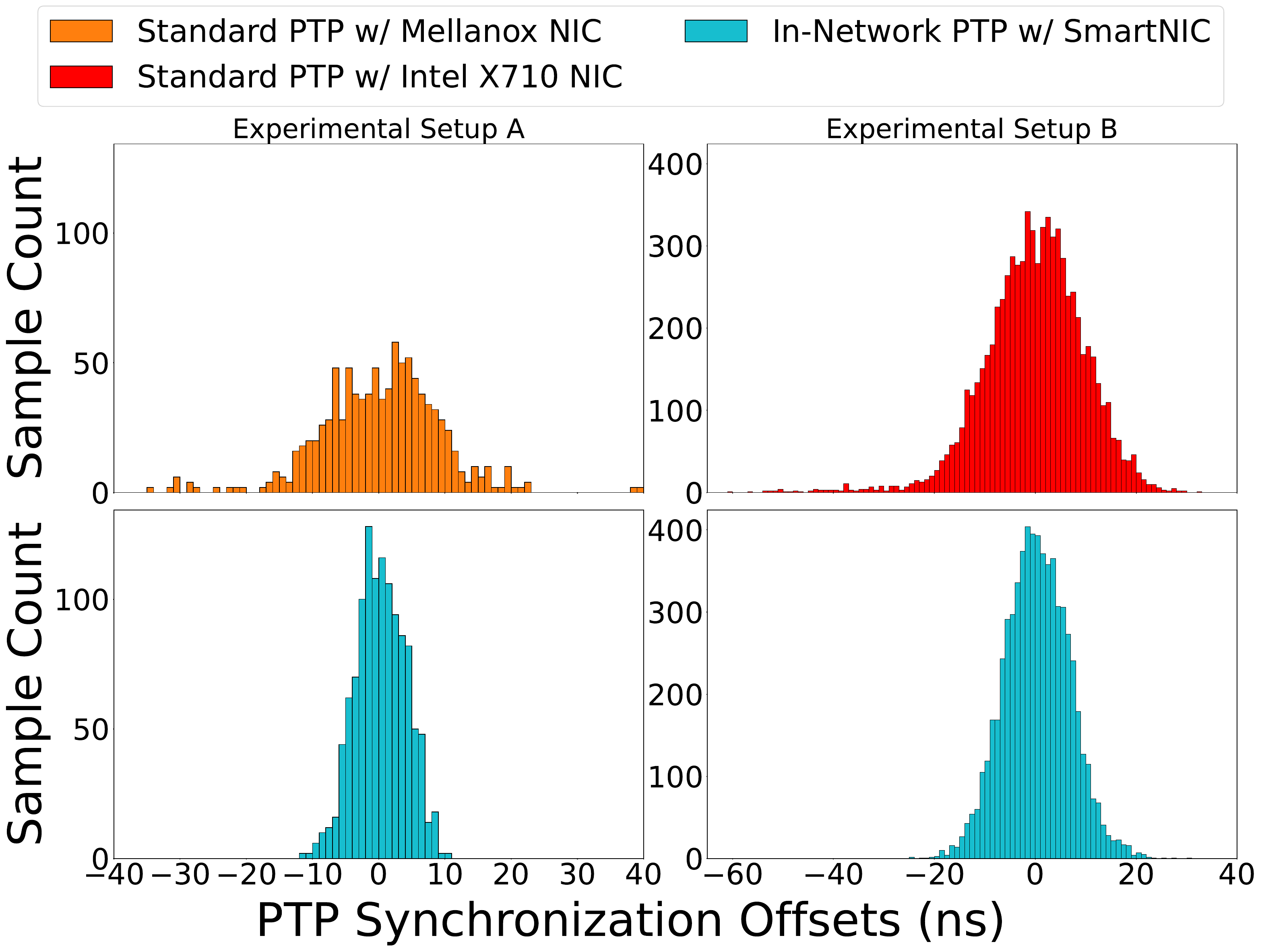}
    \captionof{figure}{Standard \& In-Network PTP are evaluated b/w the same two cloud nodes over the same network path, with only the client's NIC \& dataplane changed in each experimental setup. \textbf{Setup A}[Mellanox vs. FPGA] \& \textbf{Setup B} [Intel vs. FPGA].}
    \label{fig:sync_accuracy}
\end{figure}

Fig.~\ref{fig:sync_accuracy} shows the distribution of synchronization offsets for both experimental setups. In \textbf{Setup A}, the conventional Mellanox-based host PTP exhibits a mean absolute offset of $14.6$~ns, a std dev of $34.2$~ns, and a p99 offset of $160$~ns. In comparison, the FPGA SmartNIC reduces the mean absolute offset to $3.0$~ns, the std dev to $3.8$~ns, and the p99 offset to $9.2$~ns. In \textbf{Setup B}, the Intel X710-based \textit{linuxptp} baseline achieves a mean absolute offset of $7.54$~ns, a  std dev. of $9.89$~ns, and a p99 offset of $31.0$~ns, whereas the FPGA SmartNIC achieves a mean absolute offset of $4.03$~ns, a  std dev. of $5.10$~ns, and a p99 offset of $13.5$~ns.

Across both setups, the In-Network PTP w/ SmartNIC exhibits lower steady-state offset variability and substantially smaller tail offsets than the corresponding standard host-based PTP. The SmartNIC applies PHC corrections through a deterministic hardware pipeline without relying on host-side NIC queues, OS scheduling, userspace processing, or driver-mediated control paths. The observed improvements are therefore consistent with the reduced processing variability enabled by moving the PTP synchronization loop into the dataplane, resulting in more stable end-to-end synchronization between the PTP server and client.

\subsection{Synchronization Time to Convergence}

The strongest causal relationship of moving the PTP synchronization loop into the dataplane is the convergence time of how soon the offsets between the client and server settle into a steady state in an idle network scenario. This is because, in theory, the SmartNIC can react to clock error and apply PHC corrections faster as the measurement/timestamping to control/computation to actuation/adjustment path no longer traverses the host software stack.

\begin{figure} 
    \centering
    \includegraphics[width=\columnwidth]{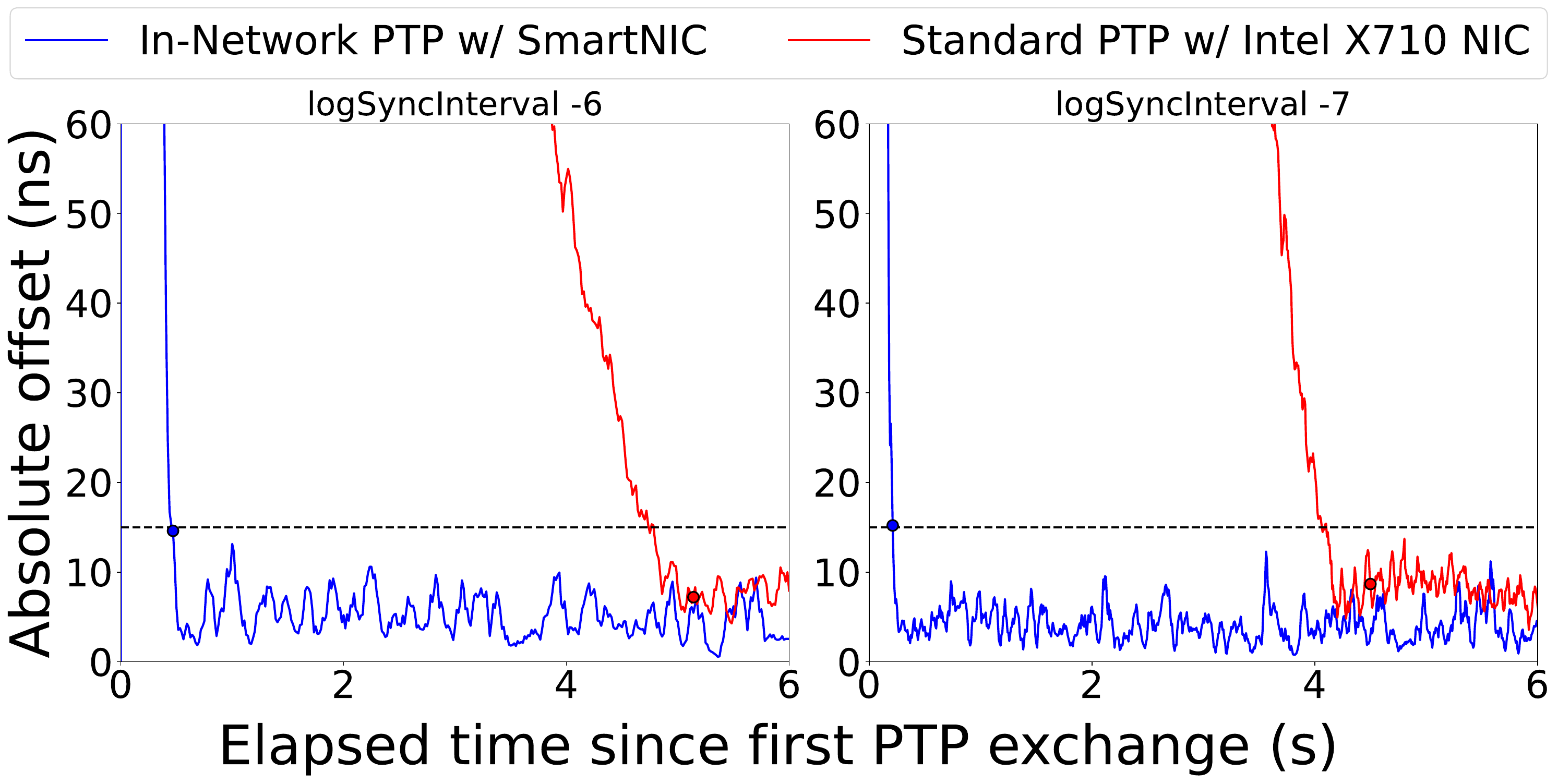}
    \captionof{figure}{Convergence time of Standard PTP w/ Intel NIC compared to In-Network PTP w/ FPGA SmartNIC.}
    \label{fig:convergence_time}
\end{figure}

Hence, we perform the convergence time comparison between the conventional PTP with an Intel X710 NIC and the FPGA implementation of the SmartNIC, both deployed on the same server-client node setup keeping the same network path and layer configuration. We evaluate the convergence time with synchronization rates of 64 and 128 exchanges per second i.e. (\texttt{logSyncInterval}=\{-6,-7\}) for both NIC types, setting the convergence threshold to twenty consecutive exchanges under $15$~ns. We perform five runs for each NIC and take the average convergence time of all the runs. Fig.~\ref{fig:convergence_time} shows the median run of the convergence times of the Intel X710 NIC and the SmartNIC for both synchronization rates. For (\texttt{logSyncInterval=-6}) the average convergence time for conventional PTP w/ Intel X710 NIC is $4.760$~s and In-network PTP w/ FPGA SmartNIC is $0.469$~s; for (\texttt{logSyncInterval=-7}) the average convergence time for conventional PTP w/ Intel X710 NIC is $4.256$~s and In-network PTP w/ FPGA SmartNIC is $0.211$~s.

Across both synchronization rates, the In-Network PTP w/ SmartNIC consistently reaches the convergence threshold substantially faster than the conventional host-based PTP implementation. This result indicates that moving PTP processing and PHC discipline into the SmartNIC dataplane improves the transient synchronization behavior of the client by allowing clock corrections to be computed and applied without traversing the host software stack. Together with the steady-state synchronization results, these experiments show that in-network PTP processing can both accelerate convergence and maintain more stable synchronization after convergence.

\subsection{FPGA Resource Utilization}

The PTP engine is implemented entirely as a streaming, fixed-point RTL datapath to minimize control overhead and avoid expensive floating-point arithmetic. The offset estimator, moving-average filter, and PI servo are pipelined so that timestamp differencing, filtering, and control computation can proceed at line rate, while the PHC uses a fixed-point accumulator to support sub-nanosecond frequency adjustments. Timestamp and offset values are maintained in normalized seconds, nanoseconds, and fractional representations, allowing fine-grained synchronization without requiring wide floating-point operators.

The architecture also separates coarse phase correction from fine steady-state frequency discipline using a configurable threshold in the offset estimator. This allows large synchronization errors to bypass the fine-control path, while smaller errors are processed through the filter and PI servo. Together, these choices keep the datapath arithmetic simple, deeply pipelined, which is reflected in the low post-implementation LUT, FF, and DSP utilization reported in Table~\ref{tab:fpga_utilization}.

\begin{table}[ht]
\centering
\caption{PTP Engine w/o P4 Pipelines}
\label{tab:fpga_utilization}
\begin{tabular}{lrrr}
\hline
\textbf{Resource} & \textbf{Utilized} & \textbf{Available} & \textbf{Utilization (\%)} \\
\hline
LUT & 6,042  & 1,303,680 & 0.46 \\
FF  & 16,495 & 2,607,360 & 0.63 \\
DSP & 10     & 9,024     & 0.11 \\
\hline
\end{tabular}
\end{table}

The P4 RX and TX engines are implemented using VitisNetP4, which compiles high-level P4 programs into RTL. Because VitisNetP4 does not expose direct control over the generated microarchitecture, the resulting area and performance characteristics are largely determined by the toolchain rather than by our RTL design choices. The average utilization of the P4 engines is 5\% each of the total LUTs on the U280.
\section{Discussion \& Future Work}

While our results show that moving PTP processing and PHC discipline into the SmartNIC can reduce convergence time and synchronization variability associated with host-side processing under the evaluated conditions on our cloud testbed, the magnitude of this improvement may depend on the commodity NIC and clock hardware used for the baseline. A direct comparison between the FPGA SmartNICs and conventional NICs for PTP is difficult as they can differ in oscillator quality \cite{loschmidt_ptp, ingram_ptp}, temperature-dependent drift, buffer sizes, and queuing behavior, which can affect \textit{linuxptp} configurations, supported synchronization rates, and convergence characteristics. 

The current design leaves parts of the end-to-end PTP synchronization path on host-based software processing. \textit{Delay\_Req} generation and transmission remain host-based, and the PTP server continues to rely on software processing. Future work will move \textit{Delay\_Req} generation and transmission into the client SmartNIC, extend in-network processing to the PTP server, and evaluate the resulting end-to-end hardware synchronization loop. We also plan to study network-load sensitivity as well as scale the system beyond the current two-node setup to evaluate synchronization across multiple nodes.

\section{Conclusion}

This paper proposes a SmartNIC architecture that, to our knowledge, is the first implementation that performs true in-network PTP processing, specifically applicable for heterogeneous cloud environments as it eliminates host-based PTP processing; utilizing P4-programmable pipelines interfaced with custom RTL logic. Our SmartNIC architecture performs the functions required for $ns$-scale time synchronization, including PTP packet processing, timestamping, offset estimation \& PDV filtering, and PHC adjustment in the dataplane. We implement our design on an FPGA platform and deploy it on a cloud testbed. We experimentally show a \textbf{\(99{.}992\%\)} reduction in PTP processing time achieved by our design, as well as improvements in synchronization convergence time, precision and jitter compared to a conventional PTP implementation, in the same experimental setups under the evaluated conditions on our cloud testbed.

\bibliographystyle{IEEEtran}
\bibliography{IEEEabrv,references.bib}

\end{document}